\documentclass[twocolumn]{aastex702}
\usepackage{amsmath}
\definecolor{revisionorangered}{HTML}{C2410C}

\shorttitle{Strongly Lensed Ly$\alpha$ Candidates}
\shortauthors{Huang et al.}

\begin{document}

\title{Lenses in the Lines: Eight Strongly Lensed Ly$\alpha$ Emitter Candidates\\
from Spectroscopic Searches and Euclid Imaging}

\correspondingauthor{Ran Li}

\author{Dingfeng Huang}
\affiliation{School of Physics and Astronomy, Beijing Normal University, Beijing 100875, China}
\email{dfhuang@mail.edu.bnu.cn}

\author{Ran Li}
\affiliation{School of Physics and Astronomy, Beijing Normal University, Beijing 100875, China}
\email[show]{liran@bnu.edu.cn}

\author{Xiaoyue Cao}
\affiliation{Institute for Astrophysics, School of Physics, Zhengzhou University, Zhengzhou 450001, China}
\email{xycao@zzu.edu.cn}

\author{Yunlong Yin}
\affiliation{National Astronomical Observatories, Chinese Academy of Sciences, 20A Datun Road, Chaoyang District, Beijing 100101, China}
\affiliation{School of Astronomy and Space Science, University of Chinese Academy of Sciences, Beijing 100049, China}
\email{yinyl@bao.ac.cn}

\author{Rui Li}
\affiliation{Institute for Astrophysics, School of Physics, Zhengzhou University, Zhengzhou 450001, China}
\email{liruiww@zzu.edu.cn}

\author{Liang Gao}
\affiliation{Institute for Astrophysics, School of Physics, Zhengzhou University, Zhengzhou 450001, China}
\affiliation{School of Physics and Astronomy, Beijing Normal University, Beijing 100875, China}
\email{lgaozzu@zzu.edu.cn}

\author{Xianghao Ma}
\affiliation{National Astronomical Observatories, Chinese Academy of Sciences, 20A Datun Road, Chaoyang District, Beijing 100101, China}
\affiliation{School of Astronomy and Space Science, University of Chinese Academy of Sciences, Beijing 100049, China}
\affiliation{School of Physics and Astronomy, Beijing Normal University, Beijing 100875, China}
\email{maxianghao21@mails.ucas.ac.cn}

\author{Zheng Fang}
\affiliation{School of Physics and Astronomy, Sun Yat-sen University, DaXue Road 2, 519082, Zhuhai, People’s Republic of China}
\email{fangzh36@mail2.sysu.edu.cn}

\author{Kaihao Wang}
\affiliation{Kapteyn Astronomical Institute, University of Groningen, P.O Box 800, 9700 AV Groningen, The Netherlands}
\email{leowkh765@gmail.com}

\begin{abstract}
Strongly lensed Ly$\alpha$ emitters offer a magnified view of compact star-forming regions and of how Ly$\alpha$ photons escape from distant galaxies.
Finding these systems has been challenging because their identification requires both spectroscopic evidence for Ly$\alpha$ emission from a background source and spatially resolved imaging that reveals a morphology consistent with strong lensing.
Here we use Euclid Data Release 1 imaging to assess strong-lens candidates selected from survey spectroscopy.
We combine published candidate catalogs with a search for background Ly$\alpha$ emission in DESI DR1 spectra of foreground galaxies.
Of the 45 systems with usable Euclid Visible Instrument imaging, eight emerge as high-confidence candidates, with inferred source redshifts of $z = 2.08$--$2.72$.
Five of the eight have no counterparts in the Euclid strong-lens catalogs examined here.
These results demonstrate that combining wide-area Euclid imaging with survey spectroscopy provides an efficient route to identifying candidates for strongly lensed Ly$\alpha$ emitters and, more broadly, other lensed emission-line galaxies.
\end{abstract}


\section{Introduction}

Ly$\alpha$ emission enables the study of faint star-forming galaxies at high redshift and probes the neutral gas through which the photons escape \citep{Ouchi2020,Trainor2016}.
Strong gravitational lensing magnifies Ly$\alpha$ emitters (LAEs) and improves the effective spatial resolution in the source plane.
In highly magnified systems, rest-frame ultraviolet imaging can resolve individual star-forming clumps at resolutions of order 100\,pc \citep{Cornachione2018}, while spatially resolved spectroscopy can map extended Ly$\alpha$ haloes relative to the stellar continuum \citep{Claeyssens2022}.
The steep surface-brightness gradients of these compact clumps also make the lensed images sensitive to small deflections.
The resulting local distortions in the arcs can reveal low-mass dark matter subhaloes in the foreground lens and haloes along the line of sight, making galaxy--LAE lenses promising laboratories for studying dark matter on small scales \citep{Shu2016a,Cao2020,Ritondale2019}.

Spectroscopic observations and high-resolution imaging provide complementary evidence for identifying galaxy--LAE strong-lens systems. In fibre spectra targeting foreground galaxies, Ly$\alpha$ emission from a background source may be superimposed on the foreground galaxy spectrum. The BELLS GALLERY and LESSER surveys exploited this signature to identify candidate background Ly$\alpha$ emission lines in the residual spectra after subtracting the foreground galaxy models \citep{Shu2016a,Cao2020}. However, the detection of a background emission line alone does not establish that a system is strongly lensed. High-resolution imaging provides an important complementary test by revealing morphological features consistent with strong lensing, such as extended arcs or multiple images around the foreground galaxy. With its wide-area coverage and high spatial resolution, the Euclid Visible Instrument (VIS) is particularly well suited to the systematic morphological inspection of spectroscopically selected candidates \citep{EuclidVIS2025,EuclidOverview2025}.

In this work, we combine two samples of spectroscopically selected galaxy--LAE lens candidates: the published spectroscopic catalogues and a new sample identified by applying a LESSER-based search method to DESI spectra. We cross-match these candidates with the Euclid imaging footprint and extract images for 45 candidate systems. Combining visual inspection with spectroscopic vetting, we identify eight high-confidence candidates. One candidate is listed in the DR1 strong-lens catalogue of the Euclid Lens Identification Pipeline and Scientific Exploration (ECLIPSE) project \citep{Lines2026}, and two others were reported by the Euclid Strong Lensing Discovery Engine (SLDE) \citep{Walmsley2026,SLDEB2026}.
The remaining five candidates had not been reported in the Euclid strong-lens catalogues examined here.
We present their Euclid images and corresponding candidate Ly$\alpha$ emission lines,
and perform gravitational lens modelling using an elliptical power-law mass model to characterise the mass distributions of the foreground lenses.

\section{Data}

\subsection{Published spectroscopic catalogues}

Our first sample is compiled from three published catalogues of spectroscopically selected galaxy--LAE lens candidates. The BELLS GALLERY parent sample \citep{Shu2016a} contains 187 candidate systems identified from BOSS spectra, of which 21 were selected for HST follow-up imaging. \citet{Li2019} identified five additional candidates using a deep residual network applied to BOSS spectra. The LESSER (LEnSed laeS in the Eboss suRvey) catalogue \citep{Cao2020} contains 361 candidate systems selected from eBOSS LRG spectra, including 281 with single-peaked Ly$\alpha$ emission and 80 with double-peaked profiles. After removing duplicates among the three catalogues, we obtain a combined literature sample of 419 unique candidate systems.

In this work, we use the catalogue coordinates to cross-match these systems with Euclid imaging and adopt the reported foreground and background redshifts for subsequent spectral presentation and gravitational lens modelling.

\subsection{DESI Spectroscopy and Candidate Catalogue}

Our second sample was constructed using galaxy spectra from the first data release (DR1) of the Dark Energy Spectroscopic Instrument (DESI). We use the HEALPix-based, full-depth coadded spectra from the Iron spectroscopic reduction, together with the corresponding Redrock redshift-fitting results. The data cover 18 SURVEY \(\times\) PROGRAM combinations from the Main Survey, Survey Validation (SV1, SV2 and SV3), Commissioning (CMX), and Special observations. We select luminous red galaxy (LRG) targets using survey-specific target flags and apply uniform spectral quality criteria, yielding 3,292,471 qualified spectral records corresponding to 3,047,501 unique targets, along with 935,966 SKY control spectra. We apply the LESSER-based search method to these spectra to construct our own catalogue of candidate background LAEs. For each candidate, we record its sky coordinates, the spectroscopic redshift of the foreground galaxy, and the candidate Ly$\alpha$ emission-line wavelength, from which the background source redshift is estimated assuming a Ly$\alpha$ identification \citep{DESI2026}.

\subsection{Euclid Imaging and Strong-Lens Catalogues}

We use imaging data from Euclid DR1-Foundation to examine the morphologies of spectroscopically selected lens candidates and provide imaging constraints for subsequent gravitational lens modelling. The imaging products consist of Level 2 MER background-subtracted mosaics (`DpdMerBksMosaic`) in the optical VIS ($I_{\rm E}$) and NISP near-infrared ($Y_{\rm E}$, $J_{\rm E}$ and $H_{\rm E}$) bands. The VIS images are used for morphological inspection, while the multi-band data are combined to produce colour images. Cross-matching the candidate positions with the Euclid imaging footprint yields 45 systems with available VIS imaging, including 40 covered by wide-mode mosaics and five by deep-mode mosaics in the COSMOS field. To identify previously reported lens candidates, we compare our sample with the Euclid DR1 ECLIPSE strong-lens catalogue (v1), using its 15,072 grade A and B candidates, and the SLDE-A (v0.0.3) and SLDE-B samples. SLDE-A uses Q1 imaging, while SLDE-B includes both Q1 and pre-Q1 observations \citep{Walmsley2026,SLDEB2026}.

\section{Method}

\subsection{LESSER-based Spectroscopic Search}
\label{sec:lesser_search}

Our spectroscopic search follows LESSER \citep{Cao2020}, which identifies candidate background Ly$\alpha$ emitters through emission-line residuals in foreground LRG spectra. We apply this approach to DESI DR1 coadded spectra, selecting LRG targets with reliable galaxy redshifts and valid fibre status. The main adjustments for DESI are the reconstruction of foreground models from the Redrock best-fitting redshifts and template coefficients, including the instrumental resolution, the use of DESI spectral masks and native pixel sampling, and the rescaling of inverse-variance weights to account for residual noise.

After subtracting the foreground models and applying spectral masks, we search the residuals over 3700--4800\,\AA, corresponding to Ly$\alpha$ redshifts of approximately $2.04<z_{\mathrm s}<2.95$, using an inverse-variance-weighted Gaussian matched filter with $\sigma_v=150\,\mathrm{km\,s^{-1}}$. We adopt S/N $>5$ for the extended DESI search. Adjacent above-threshold bins are grouped into individual detections. We require at least 80 per cent effective kernel coverage and exclude spectra with more than five detections.

We then reject detections at wavelengths with anomalous concentrations of residual features in either the foreground rest frame or the observed frame. Potential [O\,\textsc{ii}] contaminants are removed based on the detection of associated emission lines. We additionally search for companion lines expected under the Mg\,\textsc{ii}, C\,\textsc{iii}], C\,\textsc{iv}, and He\,\textsc{ii} hypotheses. We flag candidates with possible ultraviolet-line identifications and retain them in the parent spectroscopic catalogue. The resulting DESI sample comprises 3230 Ly$\alpha$ candidates, of which 833 are flagged as potential contaminants. Further details of the spectroscopic selection are provided in Appendix~\ref{app:spectroscopic_search}.

\subsection{Euclid Imaging and Footprint Matching}

\begin{figure}[!htbp]
    \centering
    \includegraphics[width=\columnwidth]{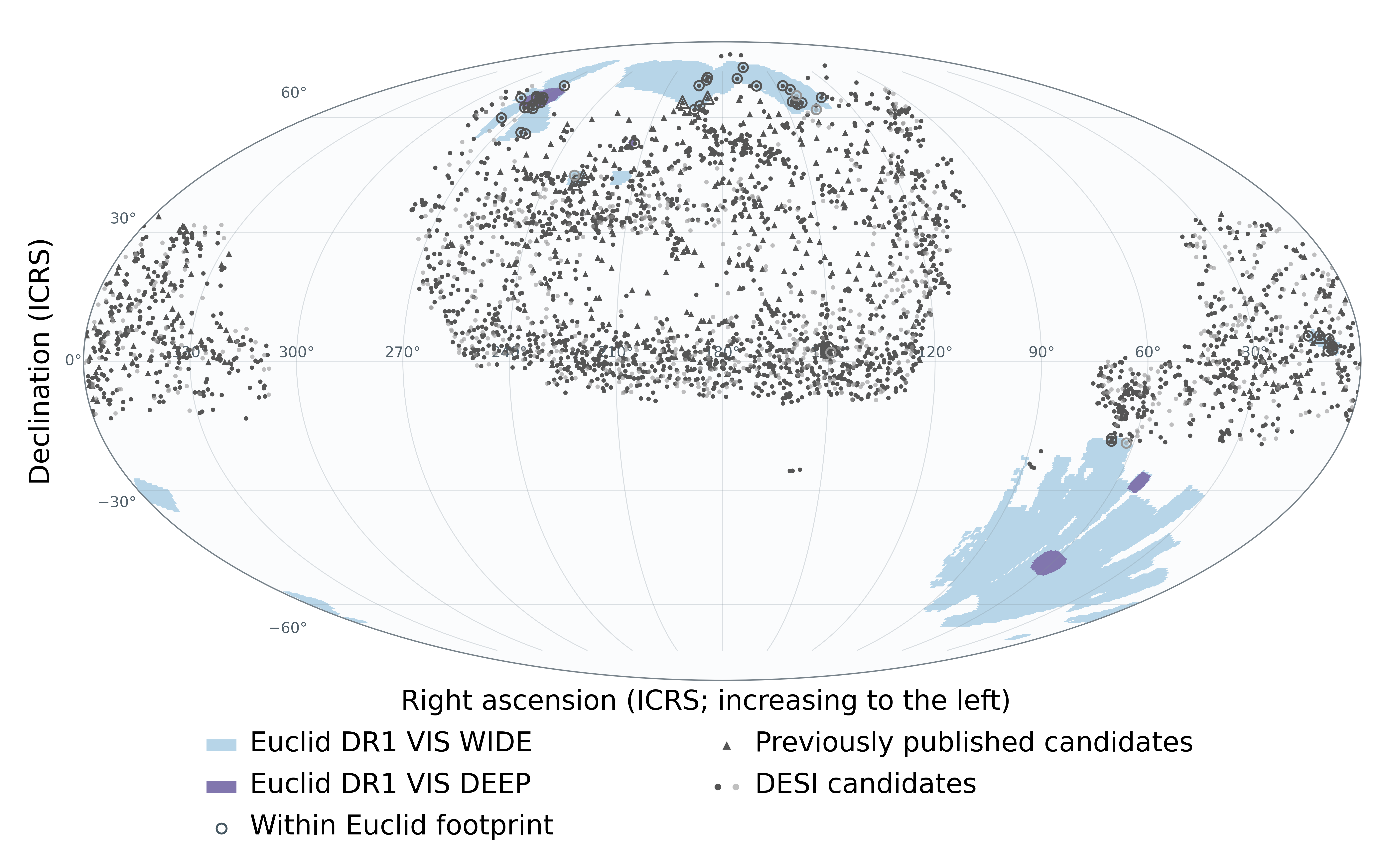}
    \caption{Sky distribution of the DESI and combined samples of Ly\(\alpha\) emitter candidates in an ICRS Mollweide projection. Light blue and purple regions indicate the Euclid DR1 VIS WIDE and DEEP footprints, respectively. Circles denote DESI candidates, with dark and light grey indicating candidates without contamination flags and possible contaminants. Triangles represent catalogue candidates. Enlarged outlines highlight candidates within the Euclid footprints.}
    
    \label{fig:footprint}
\end{figure}

Combining the samples yields a total of 3646 Ly$\alpha$ candidates. We cross-matched the positions of the combined spectroscopic candidates with the Euclid DR1 VIS WIDE and DEEP footprints, as shown in Fig.~\ref{fig:footprint}. A total of 59 candidates fall within the nominal footprints, of which 45 have usable VIS imaging data. 

\subsection{Visual Inspection and Catalogue Cross-matching}
The 45 candidates with usable Euclid VIS imaging were initially screened by three experts, yielding 11 systems for further examination. These systems were subsequently reviewed by six experts, who assessed whether the structures surrounding the foreground galaxies were consistent with strong-lensing morphologies, such as arcs, possible counterimages, and multiple images. After visual inspection and the spectroscopic check described in Section~\ref{sec:lesser_search}, eight systems remain in the final sample.

\begin{deluxetable*}{cllrrrrrr}
\tabletypesize{\small}
\tablewidth{\textwidth}

\tablecaption{
Coordinates and spectroscopic properties of the eight selected strong-lens candidates. The labels (a--h) are consistent with 
those used throughout the figures. The foreground redshifts 
($z_{\rm l}$) are obtained from DESI or SDSS/BOSS spectroscopy, 
while the source redshifts ($z_{\rm s}$) assume a Ly$\alpha$ 
identification. The reported S/N values are derived from the 
matched-filter search.
\label{tab:selected_candidates}
}

\tablehead{
\colhead{Label} &
\colhead{Euclid ID} &
\colhead{Instrument} &
\colhead{RA (deg)} &
\colhead{Dec (deg)} &
\colhead{$z_{\rm l}$} &
\colhead{$z_{\rm s}$} &
\colhead{$\lambda_{\rm cand}$ (\AA)} &
\colhead{S/N}
}

\startdata
(a) & EUCL J003102.70+024559.5 & DESI      &   7.76127 &  2.76652 & 1.1372 & 2.4213 & 4159.2 &  6.34 \\
(b) & EUCL J095808.19+015057.6 & DESI      & 149.53412 &  1.84933 & 0.9359 & 2.6615 & 4451.2 & 15.70 \\
(c) & EUCL J100240.14+022047.6 & DESI      & 150.66725 &  2.34655 & 0.9815 & 2.0804 & 3744.8 &  5.09 \\
(d) & EUCL J093633.46+640334.8 & DESI      & 144.13940 & 64.05966 & 0.3243 & 2.0752 & 3738.4 &  5.03 \\
(e) & EUCL J152044.51+420254.1 & SDSS/BOSS & 230.18545 & 42.04837 & 0.5441 & 2.6928 & 4488.5 &  6.29 \\
(f) & EUCL J004433.72+054945.1 & DESI      &  11.14052 &  5.82920 & 0.7911 & 2.6720 & 4464.0 & 18.53 \\
(g) & EUCL J175804.75+661103.9 & DESI      & 269.51978 & 66.18443 & 0.9173 & 2.7155 & 4516.8 &  5.57 \\
(h) & EUCL J100130.52+021903.2 & SDSS/BOSS & 150.37717 &  2.31755 & 0.6964 & 2.5014 & 4256.0 &  7.41
\enddata

\end{deluxetable*}

\subsection{Lens Modelling}
We modelled the selected lens candidates using Lens-Orchestra \citep{Cao2026LensOrchestra}, a multimodal agent-assisted framework built upon TinyLensGPU \citep{Cao2025}. The large language model (LLM) agent examines multiband colour composites and segmentation maps to identify contaminating objects and estimates the Einstein radius from candidate arcs or multiple images to guide the initial model priors. TinyLensGPU then performs pixel-level forward modelling and parameter inference on the Euclid VIS images.

The modelling begins with a singular isothermal ellipsoid (SIE)\citep{Kormann1994} and external shear, with the lens and source light represented by multi-Gaussian expansions (MGEs)\citep{Cappellari2002, He2024}. After subtracting the foreground light, the background source is reconstructed using regularized semi-linear inversion \citep{Warren2003,Suyu2006}. At each stage, the agent evaluates the residuals, source reconstruction, and parameter posteriors to determine whether to proceed, adjust the fitting configuration, or request human review. Non-linear parameters are sampled using \texttt{nautilus} \citep{Lange2023}. Following refinement of the mass model and source regularization, the final stage adopts an elliptical power-law (EPL) mass profile with external shear.

\subsection{Elliptical Power-law Mass Model}
We adopt an elliptical power-law (EPL) profile to describe the smooth total mass distribution of the main lens, following the parametrization of \citet{Tessore2015} and \citet{CaoJackpot}. The dimensionless surface mass density (convergence) is given by

\begin{equation}
\begin{aligned}
\kappa(R_\epsilon) &= \frac{\Sigma(R_\epsilon)}{\Sigma_{\mathrm{crit}}}
= \frac{3-\gamma}{2}
\left(\frac{\theta_{\mathrm E}}{R_\epsilon}\right)^{\gamma-1},
\\
R_\epsilon &= \sqrt{q x'^2+\frac{y'^2}{q}},
\end{aligned}
\end{equation}

where \(\Sigma_{\mathrm{crit}}\) is the critical surface mass density, \((x',y')\) are angular coordinates centred on the lens and aligned with its principal axes, and \(q\) is the minor-to-major axis ratio of the projected mass distribution. The parameter \(\theta_{\mathrm E}\) denotes the circularized Einstein radius, while \(\gamma\) is the three-dimensional total mass density slope, defined by \(\rho_{\mathrm{tot}}\propto r^{-\gamma}\), with \(1<\gamma<3\). The isothermal case (\(\gamma=2\)) corresponds to the SIE model. We also include external shear to account for tidal effects from neighbouring galaxies and line-of-sight structures.

\section{Results}

\subsection{Selected Lens Candidates}
\label{sec:selected_lens_candidates}

Our spectroscopic search and subsequent inspection of Euclid imaging yield eight strong-lens candidates with possible background LAEs. Of the eight final candidates, only (f) EUCL J004433.72+054945.1 has a counterpart in the Euclid DR1 ECLIPSE catalogue \citep{Lines2026}. Two other retained systems were reported by the SLDE. These are (g) EUCL J175804.75+661103.9 in the Q1 catalogue \citep{Walmsley2026} and (h) EUCL J100130.52+021903.2 in the pre-Q1 COSMOS imaging \citep{SLDEB2026}. The remaining five have no counterpart in these Euclid samples. 

The coordinates and spectroscopic properties of the eight systems are summarized in Table~\ref{tab:selected_candidates}. Six systems have DESI spectra, while the remaining two have SDSS/BOSS spectra. The foreground lens redshifts ($z_{\rm l}$) are obtained from spectroscopic measurements, while the background source redshifts ($z_{\rm s}$) are inferred under the assumption that the detected emission features correspond to Ly$\alpha$ at a rest-frame wavelength of 1215.67~\AA. 

\subsection{Imaging and Spectroscopic Evidence}
\label{sec:imaging_spectroscopic_evidence}

\begin{figure*}[!t]
    \centering
    \includegraphics[width=\textwidth]
    {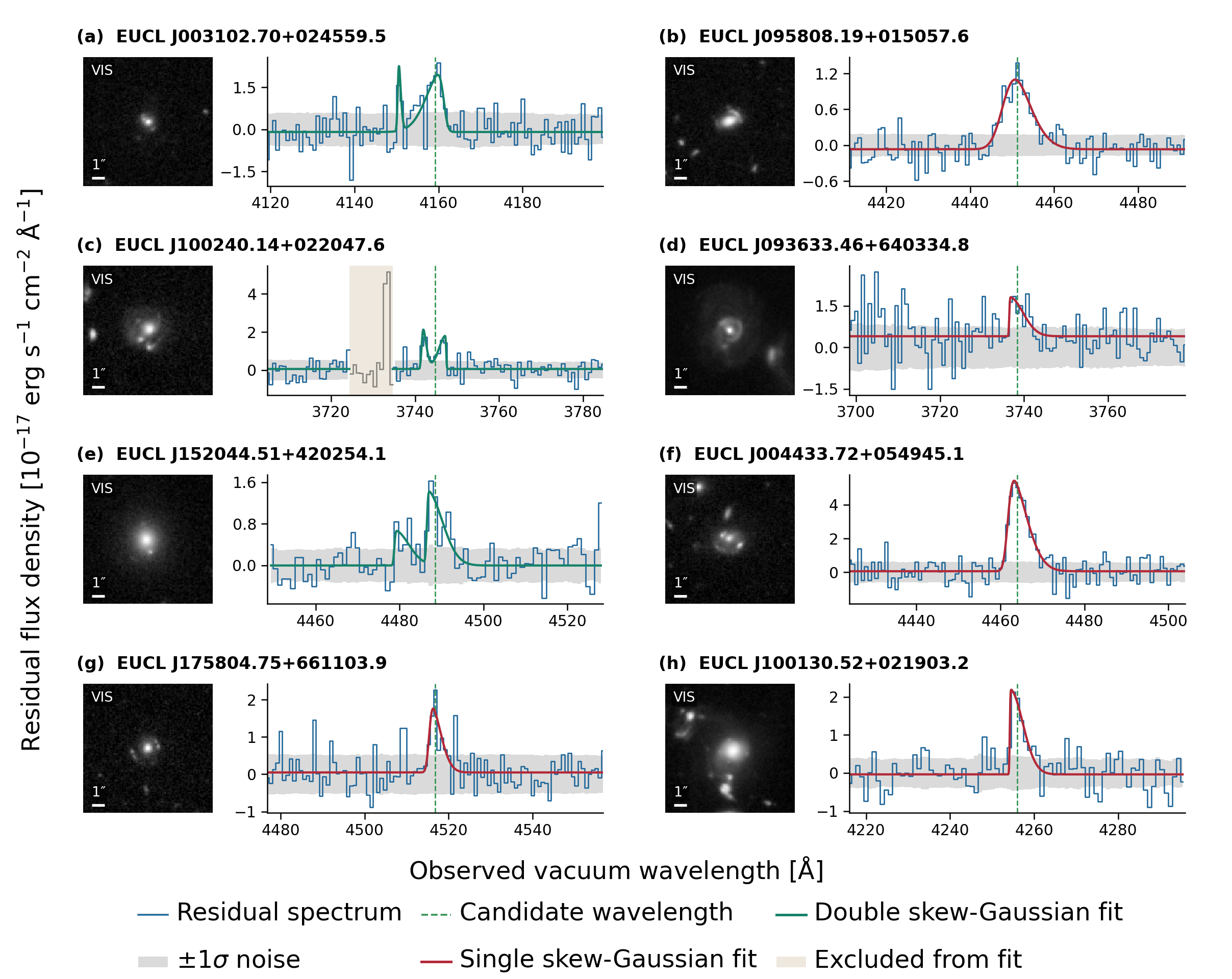}
    \caption{
    Euclid VIS images and corresponding emission-line profiles of the eight selected lens candidates (a--h).
    Blue stepped curves show the residual spectra after foreground subtraction, with grey bands indicating the $\pm1\sigma$ uncertainties.
    Red and teal curves represent the adopted single- and double-skew-Gaussian fits, respectively.
    Green dashed lines mark the candidate wavelengths, while beige shading indicates pixels excluded from fitting.
    White scale bars in the VIS images indicate $1''$.
    }
    \label{fig:line_profiles}
\end{figure*}

Figure~\ref{fig:line_profiles} pairs the Euclid VIS image of each candidate with its residual spectrum around the candidate Ly$\alpha$ line.

To investigate possible double-peaked emission-line structures, we follow LESSER and apply a 75~km~s$^{-1}$ Gaussian filter to the residual spectra, searching for secondary peaks on the blue side of the primary emission feature with S/N $>2.5$. Three systems (panels a, c, and e) satisfy this criterion. We adopt double-skew-Gaussian models for these three systems and single-skew-Gaussian models for the remaining five.

We fit each residual spectrum within $\pm40$~\AA{} of the observed candidate wavelength using one or two skew-Gaussian components and a constant baseline. The line and baseline parameters are fitted jointly by minimizing the inverse-variance-weighted $\chi^2$, with the model flux density averaged over each native spectral pixel. The resulting fits are shown in Figure~\ref{fig:line_profiles}. For the spectrum in panel~(c), we exclude 13 pixels with central wavelengths in the range 3724.37--3734.67~\AA{} to avoid the anomalous feature near 3732.8~\AA{} discussed in Section~\ref{sec:contaminant_rejection}.

The combined morphological and spectroscopic evidence supports the interpretation of these systems as strong-lens candidates.

\subsection{Mass--Slope Distribution}
\label{sec:mass_slope}
We modelled five of the eight lens candidates---(a), (b), (d), (f), and (g)---using an EPL mass profile with external shear and pixelized source reconstruction. The data, best-fitting models, and reconstructed sources are shown in Figure~\ref{fig:lens_models} in Appendix~\ref{app:lens_modelling}.

Figure~\ref{fig:mass_slope} compares their projected masses and total mass-density slopes with those of 41 SLACS and 16 BELLS GALLERY lenses \citep{Etherington2022, Etherington2023}, with the projected masses of the comparison samples recalculated using the same EPL aperture definition and Planck15 cosmology (with BELLS GALLERY redshifts from \citealt{Shu2016a}). System (g) yields the cleanest fit, with a projected mass consistent with the comparison samples and a nearly isothermal density slope ($\gamma = 2.07^{+0.19}_{-0.13}$). The slope estimates for the remaining four systems, marked by dashed circles, should be interpreted with caution due to uncertainties in the identification of lensed images, foreground-light subtraction, or limitations of the adopted mass model. A detailed discussion of individual systems is provided in Appendix~\ref{app:lens_modelling}.

\begin{figure}[!htbp]
    \centering
    \includegraphics[width=\columnwidth]{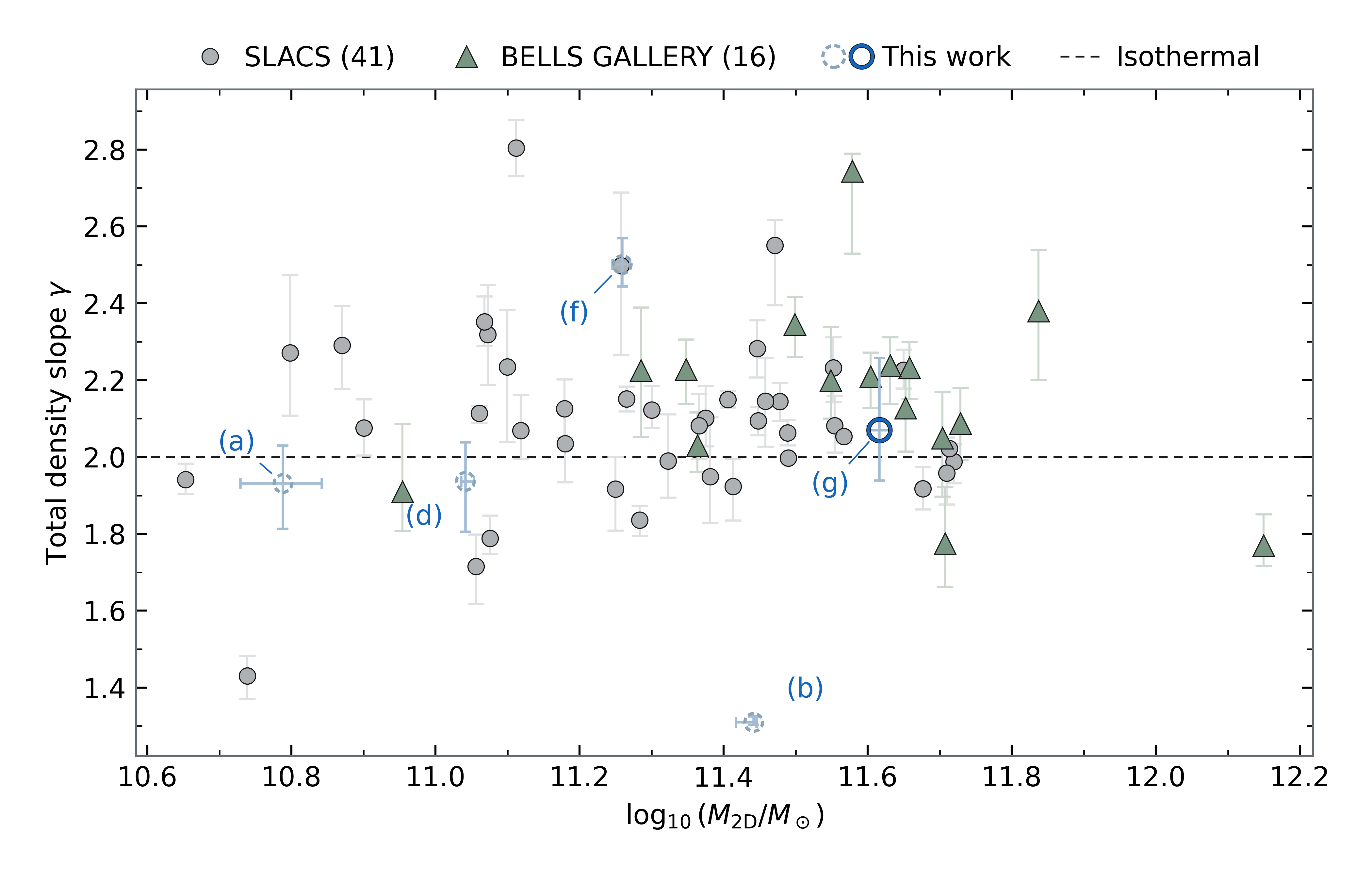}
    \caption{
    Total mass-density slope $\gamma$ versus projected mass $M_{\rm 2D}$ within the EPL normalization ellipse, assuming Planck15 cosmology.
    Grey circles and green triangles represent 41 SLACS and 16 BELLS GALLERY lenses, respectively \citep{Etherington2022,Etherington2023}, with BELLS GALLERY redshifts adopted from \citet{Shu2016a}.
    Open blue circles indicate our five Euclid candidates, labelled as in the imaging panels, with dashed outlines marking systems with less reliable slope estimates.
    Error bars show the 16th--84th posterior percentiles for our candidates and the published slope uncertainties for the comparison samples.
    The horizontal dashed line indicates the isothermal slope ($\gamma=2$).
    }
    \label{fig:mass_slope}
\end{figure}

\section{Conclusions}

We cross-matched candidates from published spectroscopic catalogues and our DESI DR1 search with Euclid DR1 imaging and inspected 45 systems with usable VIS images. The joint imaging and spectroscopic evidence yielded eight high-confidence candidates for strongly lensed Ly$\alpha$ emitters (LAEs), with inferred source redshifts of $z_{\rm s}=2.08$--$2.72$. Five of the eight candidates have no counterparts in the previously published Euclid strong-lens catalogues we examined. We modelled five of the eight systems using elliptical power-law mass profiles. The system with the most reliable fit has a projected mass consistent with those of SLACS and BELLS GALLERY lenses and a nearly isothermal density slope ($\gamma = 2.07^{+0.19}_{-0.13}$), while the slope estimates for the remaining four systems should be interpreted with caution.

Our spectroscopic search complements imaging-based strong-lens searches in Euclid data. The sensitivity of imaging-based searches depends on the brightness of the lensed source and the lensing morphology. Lenses with faint arcs, small Einstein radii, or poorly resolved multiple images can be difficult to identify. Taking our sample as an example, (b) and (d) show prominent arc-like structures, while the morphology of (c) is more ambiguous and the candidate lensed images in (e) and (h) are relatively faint (Figure~\ref{fig:colour_images}). These morphological and observational characteristics may help explain why some of our candidates were missed by imaging-based searches. However, the detection of a background emission line can flag such systems without relying on the recognition of lensing features.

This work establishes a practical framework for extending the search for strongly lensed LAEs to larger samples. Spectroscopic selection identifies sightlines with evidence for a background emitter, and Euclid imaging allows us to assess the lensing interpretation and prioritise systems for follow-up. As the area covered by both Euclid and spectroscopic surveys grows, the same procedure can be applied to larger catalogues to build samples for systematic studies of LAE structure at high redshift.

For systems confirmed as strong lenses, our next step will be to examine the properties of the rest-frame ultraviolet continuum using source-plane reconstructions based on lens models constrained by Euclid VIS imaging. In highly magnified systems, we will use these reconstructions to explore the possible presence of compact star-forming regions and, where the data resolve them, measure their sizes and separations. Future integral-field spectroscopy would allow us to map Ly$\alpha$ emission in the same source plane and measure the extent of the Ly$\alpha$ halo and its offset from the ultraviolet continuum.

\begin{acknowledgments}
We acknowledge support from the National Natural Science Foundation of China (grant No.~12588202), the China Manned Space Program (scientific research grants CMS-CSST-2025-A03 and CMS-CSST-2025-A20), and the CAS Project for Young Scientists in Basic Research (grant No.~YSBR-062).

We used \href{https://openai.com/codex/}{OpenAI Codex} to assist with drafting and revising portions of the manuscript and with \LaTeX{} formatting. The authors take responsibility for the final manuscript.

This work has made use of data from the Dark Energy Spectroscopic Instrument (DESI; \url{https://www.desi.lbl.gov/}), managed by Lawrence Berkeley National Laboratory and processed by the DESI Collaboration, and from the European Space Agency (ESA) mission Euclid (\url{https://www.cosmos.esa.int/euclid}), processed by the Euclid Consortium (\url{https://www.euclid-ec.org/}).

\end{acknowledgments}

\software{Lens-Orchestra \citep{Cao2026LensOrchestra}, TinyLensGPU \citep{Cao2025}, \texttt{nautilus} \citep{Lange2023}}

\section*{Data Availability}

The spectroscopic and imaging data used in this work are publicly available through the respective data archives of DESI, SDSS, and Euclid. The LESSER catalogue is available from \citet{Cao2020}. The spectroscopic search and candidate selection codes, together with the resulting candidate catalogues and associated data products, are publicly available at \url{https://github.com/ddchristy/lae_lens_public}.

\clearpage
\appendix

\section{Details of the Spectroscopic Search}
\label{app:spectroscopic_search}

This appendix describes the spectroscopic selection summarized in Section~\ref{sec:lesser_search}.

Our spectroscopic search is based on the methodology of LESSER \citep{Cao2020}, which identifies potential background Ly$\alpha$ emitters (LAEs) through emission-line residuals in the spectra of foreground luminous red galaxies (LRGs). LESSER masks known spectral features, refits the foreground spectra using galaxy templates, and applies an inverse-variance-weighted Gaussian matched filter to the residuals. The search is performed over 3700--4800\,\AA\ with a detection threshold of S/N $>6$, followed by the rejection of systematic residuals and potential [O\,\textsc{ii}] contaminants.

We adapt this approach to DESI DR1 spectra, with modifications to the foreground spectral subtraction, emission-line detection, and contaminant rejection procedures described below.

\subsection{Foreground Spectral Subtraction}
\label{sec:foreground_subtraction}

We use the coadded spectra and associated redshift catalogues from DESI DR1 \citep{DESI2026}. We select spectra with the appropriate LRG target-selection flags \citep{Zhou2023}, requiring \texttt{OBJTYPE=TGT}, \texttt{SPECTYPE=GALAXY}, \texttt{ZWARN=0}, and \texttt{COADD\_FIBERSTATUS=0}. The corresponding target-selection fields are used for the Main Survey, Survey Validation (SV1--SV3), Commissioning (CMX), and Special observations. 

We reconstruct the foreground models using the best-fitting redshifts and galaxy template coefficients provided by the DESI Redrock pipeline \citep{Bailey2026}, accounting for the instrumental resolution matrix of each spectrum \citep{Guy2023}. The residual spectrum is obtained as
\begin{equation}
r_{c,i} = f_{c,i}^{\mathrm{obs}} - m_{c,i}^{\mathrm{fg}},
\label{eq:spectral_residual}
\end{equation}
where $c$ denotes the B, R, or Z camera, $f_{c,i}^{\mathrm{obs}}$ is the observed flux density, and $m_{c,i}^{\mathrm{fg}}$ is the reconstructed foreground model. The residuals may contain background emission lines, along with noise and systematic features arising from imperfect foreground modelling or sky subtraction.

\subsection{Emission-line Detection}
\label{sec:emission_detection}

To minimize spurious detections, we apply three sets of spectral masks. First, we adopt the observed-frame masks from the DESI Ly$\alpha$ forest analysis \citep{Ravoux2023}, which cover regions affected by sky-subtraction residuals, Galactic absorption, and other observational systematics. Within our search range of 3700--4800\,\AA, these masks exclude only three intervals: 3931--3937, 3966--3972, and 4355--4365\,\AA, corresponding to approximately 2 per cent of the wavelength range. We additionally mask 23 foreground emission-line regions adopted from \citet{Karp2026} and 12 empirical residual features from LESSER \citep{Cao2020}. Unlike the fixed observed-frame masks, these latter two sets are shifted according to the redshift of each foreground galaxy. Pixels with non-zero native instrumental masks, invalid inverse variances, or located at camera boundaries are also excluded.

Following \citet{Cao2020}, we apply an inverse-variance-weighted Gaussian matched filter with a velocity dispersion of $\sigma_v=150\,\mathrm{km\,s^{-1}}$. The Gaussian template is integrated over the native DESI pixel boundaries, and the inverse-variance weights are conservatively rescaled using the percentile dispersion of normalized residuals across the B, R, and Z cameras. Specifically, the noise-rescaling factor is defined as $s_{\mathrm{spec}}=\max[1,(Q_{0.975}-Q_{0.025})/4]$, where $Q_p$ is the $p$-th quantile of $r_i\sqrt{\mathrm{IVAR}_i}$ for valid, unmasked pixels. The matched-filter signal-to-noise ratio is calculated as
\begin{equation}
\mathrm{S/N}(\lambda_c) = \frac{\sum_i w_i g_i r_i}{\sqrt{\sum_i w_i g_i^2}},
\label{eq:matched_filter_sn}
\end{equation}
where $r_i$ is the residual flux density, $w_i=\mathrm{IVAR}_i/s_{\mathrm{spec}}^2$ is the rescaled inverse-variance weight, and $g_i$ is the pixel-averaged Gaussian template centred at $\lambda_c$.

We search for positive emission-line features over 3700--4800\,\AA, corresponding to Ly$\alpha$ redshifts of approximately $2.04<z_{\mathrm s}<2.95$. We adopt a detection threshold of S/N $>5$ for the DESI search. Consecutive above-threshold matched-filter bins are grouped into a single detection, with the highest-S/N bin defining the candidate wavelength. We require at least 80 per cent effective kernel coverage and discard spectra containing more than five such detections to reduce contamination from poorly modelled spectra.

\subsection{Rejection of Anomalous Wavelengths}
\label{sec:contaminant_rejection}

Despite spectral masking, spurious detections may remain due to foreground template mismatch, sky subtraction, or instrumental systematics. As in LESSER \citep{Cao2020}, we identify anomalous concentrations of detected peaks in both the foreground rest frame, $x_{\mathrm{rest}}=\log_{10}[\lambda_{\mathrm{hit}}/(1+z_{\mathrm l})]$, and the observed frame, $x_{\mathrm{obs}}=\log_{10}\lambda_{\mathrm{hit}}$, with wavelengths expressed in \AA. We construct histograms with a bin width of $\Delta\log_{10}\lambda=0.0003$ and estimate the local background $B_j$ from the median count of 101 neighbouring bins, with a minimum value of unity. Bins satisfying
\begin{equation}
N_j > B_j + 4\sqrt{B_j}
\label{eq:histogram_rejection}
\end{equation}
are flagged, with the exclusion extended by one bin on each side. We first apply this criterion in the foreground rest frame and then in the observed frame using the remaining candidates. The procedure is performed independently for each \texttt{SURVEY}$\times$\texttt{PROGRAM} combination.

\subsection{Identification of Contaminating Emission Lines}
\label{sec:contaminating_lines}

To identify potential non-Ly$\alpha$ contaminants, we consider five alternative line identifications: [O\,\textsc{ii}] $\lambda\lambda3727,3729$, Mg\,\textsc{ii}, C\,\textsc{iii}], C\,\textsc{iv}, and He\,\textsc{ii}. For each hypothesis, we calculate the corresponding redshift and search for expected companion lines across the DESI spectra using the same $150\,\mathrm{km\,s^{-1}}$ matched filter. For the [O\,\textsc{ii}] hypothesis, we examine H$\beta$, [O\,\textsc{iii}] $\lambda5008$, and H$\alpha$, using only native data-quality masks. Candidates are rejected as potential [O\,\textsc{ii}] contaminants if any measurable companion line has a positive S/N $\geq2.5$; otherwise, those with incomplete measurements are retained as uncertain. We apply the same companion-line search and S/N threshold to the four ultraviolet-line hypotheses. Candidates meeting this criterion are flagged as possible contaminants and retained in our full catalogue of more than 3000 spectroscopic candidates for subsequent selection and inspection.

These potential contaminants are reassessed during the final sample selection. For example, EUCL J152445.636+440949.53, listed in the ECLIPSE catalogue as EUCL-DR1-L017819, passed both our initial spectroscopic selection and visual inspection. Our companion-line analysis reveals a Mg\,\textsc{ii} emission line near 6182\,\AA{} with an S/N of 7.14, supporting the C\,\textsc{iii}] identification of the detected feature at 4212\,\AA{} and yielding a redshift of $z=1.208$. A subsequent literature search revealed that this system had previously been spectroscopically confirmed as the gravitationally lensed quasar SDSS J1524+4409 at $z_{\rm s}=1.210$ \citep{Oguri2008}, consistent with our alternative line identification. We therefore exclude this system from the final LAE sample.

\section{Euclid Images and Lens Modelling Results}
\label{app:lens_modelling}

\begin{figure*}[!t]
    \centering
    \includegraphics[width=\textwidth]{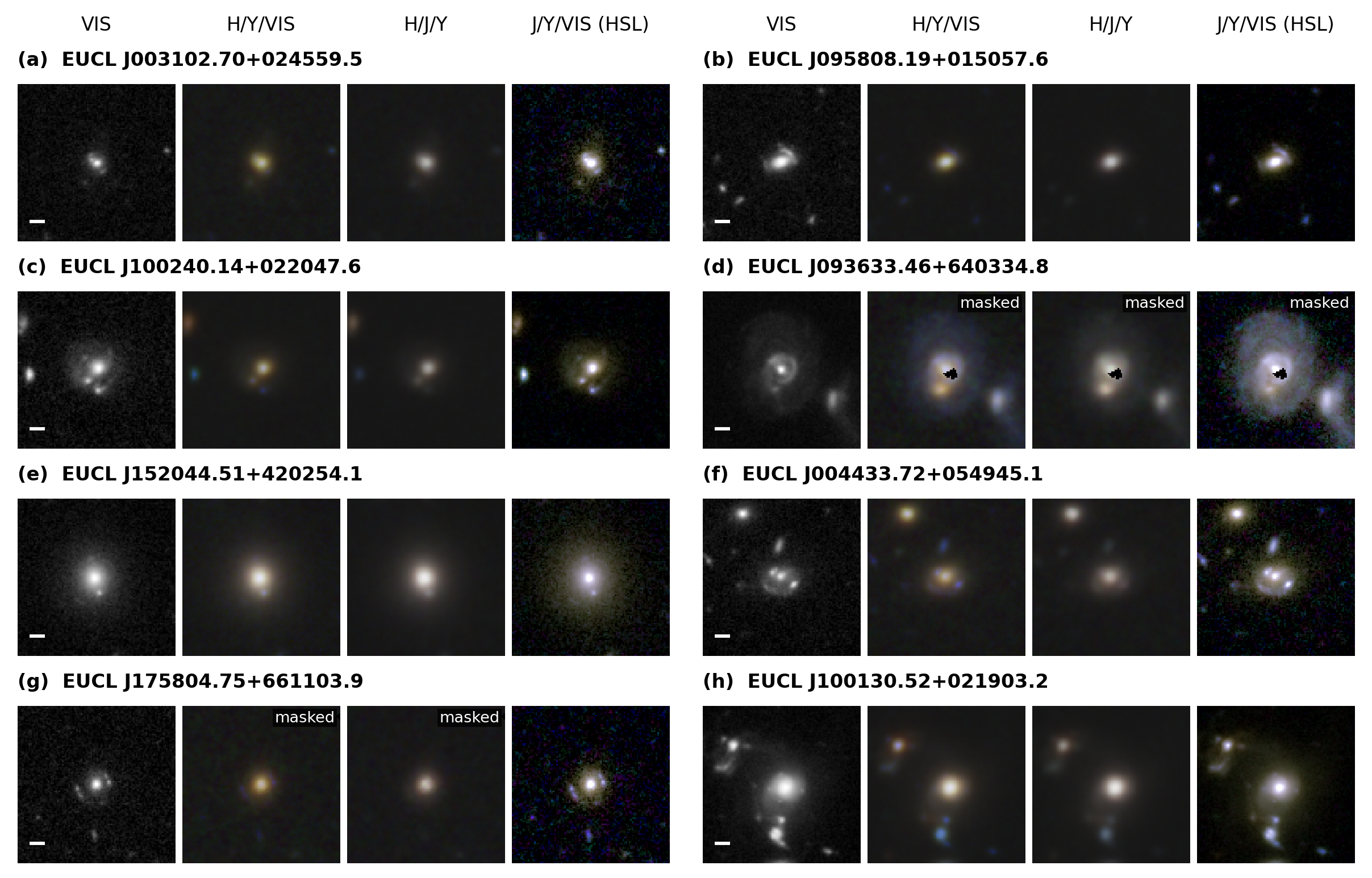}
    \caption{Euclid images of the eight selected strong-lens candidates (a--h). From left to right, the panels show the VIS image, H/Y/VIS and H/J/Y RGB composites, and a J/Y/VIS colour composite with VIS-derived HSL lightness. Each panel covers $10''\times10''$, and the white scale bars indicate $1''$. In the panels labelled ``masked'', black patches indicate missing $Y$-band data near the galaxy centre in (d) and missing $H$-band data near the upper-right edge in (g).}
    \label{fig:colour_images}
\end{figure*}

Figure~\ref{fig:colour_images} presents the Euclid VIS images and 
multi-band colour composites of the eight selected strong-lens 
candidates. The different combinations of VIS and near-infrared 
bands provide complementary views of the foreground galaxies and 
the candidate lensed features, facilitating the visual assessment 
of their lensing morphologies.

\begin{figure*}[!t]
    \centering
    \includegraphics[width=\textwidth,
    height=0.85\textheight,
        keepaspectratio
        ]{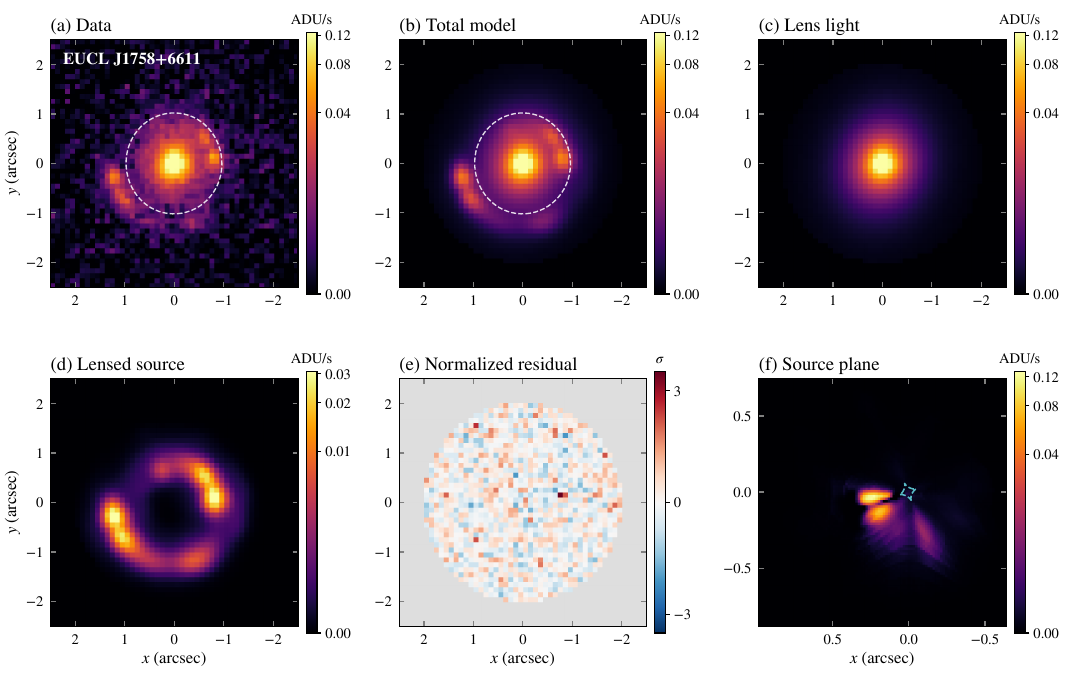}
    \caption{Elliptical power-law (EPL) plus external shear lens modelling results for candidate~(g), EUCL~J175804.75+661103.9 (EUCL~J1758+6611). The panels show (a)~the observed \textit{Euclid} VIS image, (b)~the best-fitting total model, (c)~the foreground lens-light model, (d)~the modelled lensed source emission, (e)~the normalized residuals map within the $2\arcsec$-radius circular fitting mask (grey regions are excluded), and (f)~the reconstructed source-plane surface brightness distribution. The white dashed curves in panels~(a) and~(b) denote the tangential critical curve, while the cyan dashed curve in panel~(f) indicates the corresponding tangential caustic.}
    \label{fig:lens_models}
\end{figure*}

Figure~\ref{fig:lens_models} presents the EPL lens modelling 
results and source-plane reconstructions for the five modelled 
candidates. The reliability of the inferred mass-model parameters 
varies between systems.

Among the five modelled candidates, system (g) yields the cleanest fit, with a projected mass and total mass-density slope ($\gamma = 2.07^{+0.19}_{-0.13}$, $\theta_{\rm E} = 0.99 \pm 0.02\,\arcsec$) consistent with an isothermal profile ($\gamma = 2$) and the SLACS and BELLS GALLERY comparison samples. By contrast, the slope estimates for the remaining four systems---(a), (b), (d), and (f)---should be interpreted with caution:

\begin{itemize}
    \item \textbf{System (a):} The two candidate images are nearly symmetric about the lens centre with comparable brightness, implying a source near the optical axis. For an extended source, this geometry typically yields an Einstein ring or quad; reproducing only two observed images therefore drives the model toward extreme ellipticity or external shear, predicting a quad in which two images are strongly demagnified and unseen.

    \item \textbf{System (b):} Fitting both the bright clump to the left and the upper-right arc similarly forces the model toward high ellipticity or strong external shear. The left clump may instead be a neighbouring companion or line-of-sight interloper, leaving a cusp configuration whose counterimage to the upper-right arc lies close to the lens centre and is obscured by the foreground light.

    \item \textbf{System (d):} The foreground lens is likely a spiral galaxy whose extended outer spiral arms are poorly captured by smooth parametric light models (e.g., multi-S\'ersic or MGE profiles). The resulting residuals are absorbed as lensed source light, biasing the inferred density slope $\gamma$, whereas $\theta_{\rm E}$ and the enclosed projected mass remain robust.

    \item \textbf{System (f):} Although $\theta_{\rm E}$ is tightly constrained, the single-lens EPL plus shear fit drives both the mass ellipticity and external shear to extreme values that cancel at quadrupole order, yielding an unphysical diamond-shaped ($m=4$) critical curve. This likely reflects unmodelled perturbations from the nearby galaxy $\sim 2\,\arcsec$ north of the lens or intrinsic angular complexity, so the steep inferred slope ($\gamma \approx 2.50$) should be treated with caution.
\end{itemize}

Robust slope constraints for these systems will require deeper high-resolution data to confirm faint counterimages and rule out interlopers, alongside improved foreground-light modelling \citep[e.g.,][]{He2024}, explicit modelling of nearby perturbers, and more flexible mass models beyond an EPL plus shear \citep[e.g.][]{Powell2022,Stacey2024,ORiordan2024,Lange2025,Amvrosiadis2025}.

\bibliographystyle{aasjournalv7.1}
\bibliography{lae_references}

\end{document}